\pdfoutput=1
\documentclass[letterpaper,twocolumn,10pt]{article}
\PassOptionsToPackage{hyphens}{url}
\usepackage{usenix-2020-09}
\usepackage{amsmath,amssymb}
\usepackage{booktabs,tabularx,array}
\usepackage{graphicx,xspace,caption}
\usepackage{enumitem,fvextra}
\usepackage{stfloats}
\IfFileExists{xurl.sty}{\usepackage{xurl}}{}

\newcommand{\papertitle}{No More Engine Support Required: Turning Any PyTorch Model into Fast LLM Inference}
\newcommand{\sysname}{InferGen\xspace}
\newcommand{\secref}[1]{\S\ref{#1}}
\newcommand{\mypar}[1]{\smallskip\noindent\textbf{#1}}
\newcolumntype{Y}{>{\raggedright\arraybackslash}X}

\AddToHook{env/tabularx/begin}{\footnotesize\setlength{\tabcolsep}{4pt}%
  }

\AtBeginDocument{%
  \setlength{\abovedisplayskip}{5pt plus 2pt minus 1pt}%
  \setlength{\belowdisplayskip}{5pt plus 2pt minus 1pt}%
  \setlength{\abovedisplayshortskip}{3pt plus 1pt}%
  \setlength{\belowdisplayshortskip}{3pt plus 1pt}%
}

\hypersetup{urlcolor=black,pdftitle={\papertitle},pdfauthor={Ting Sun, Yixuan Qiu, Yanru Li, Quzhe Huang, Miaolei Zhang, Guangrong He, Xupeng Miao, ChonLam Lao}}

\title{No More Engine Support Required:\\Turning Any PyTorch Model into Fast LLM Inference}
\author{%
  {\rm Ting Sun}$^{1,*}$ \quad
  {\rm Yixuan Qiu}$^{1,2}$ \quad
  {\rm Yanru Li}$^{1}$ \quad
  {\rm Quzhe Huang}$^{1}$\\[2pt]
  {\rm Miaolei Zhang}$^{1}$ \quad
  {\rm Guangrong He}$^{1}$ \quad
  {\rm Xupeng Miao}$^{3}$ \quad
  {\rm ChonLam Lao}$^{4}$\\[5pt]
  \normalsize
  $^{1}$Wizard Intelligence Learning Lab \quad
  $^{2}$Shanghai University of Finance and Economics\\[1pt]
  \normalsize
  $^{3}$Peking University \quad
  $^{4}$Tsinghua University\\[4pt]
  \footnotesize\rm
  \texttt{\{sunting, liyanru, huangquzhe, zhangmiaolei, heguangrong\}@wizardquant.com}\\[1pt]
  \footnotesize\rm
  \texttt{qiuyixuan@sufe.edu.cn} \quad
  \texttt{xupeng.miao@pku.edu.cn} \quad
  \texttt{liujl18@tsinghua.org.cn}
}
\date{}

\begin{document}

\maketitle
\begingroup
\renewcommand\thefootnote{\ensuremath{*}}%
\footnotetext{Correspondence: \texttt{sunting@wizardquant.com}.}%
\endgroup
\pagestyle{plain}
\thispagestyle{plain}

\begin{abstract}
Efficient inference is essential to both developing and
deploying large language models (LLMs).
However, existing inference engines rely on model-specific
implementations that struggle to keep pace with rapidly
evolving model architectures, leaving many models without
efficient inference support even when their definitions
and trained weights are available.
This calls for \textit{ad hoc inference}: the ability to
run efficient inference on demand without developing
a dedicated inference implementation for each model.

We present \sysname, a compiler and runtime for
model-agnostic ad hoc inference.
By analyzing operator semantics and dependencies,
\sysname automatically transforms the forward computation
used for training into incremental execution, derives
state management semantics, and lowers the resulting
program to existing inference engines including vLLM,
SGLang, and HuggingFace Transformers, as well as a
standalone native runtime.
\sysname requires no modifications to the original model
implementation.
Across nine diverse models, \sysname generates efficient
inference implementations in under 30~seconds.
For models without native engine support, \sysname improves
throughput by up to $789.1\times$ over compiled full-prefix
execution.
For models already supported by vLLM, \sysname achieves
$1.00\times$ native vLLM throughput on geometric average;
the same compiled plans also transfer to SGLang and
Transformers, tracking native Qwen3-8B within 1\% and
reaching $1.09\times$--$1.18\times$ native SGLang throughput
on hybrid LFM2-2.6B.
\end{abstract}

\section{Introduction}
\label{sec:introduction}

Efficient inference is important throughout the LLM
lifecycle, from model development~\cite{lm-eval,verl,skyrl}
to production deployment~\cite{pagedattention,sglang}.
However, unlike training, where general-purpose frameworks
support a variety of model architectures, efficient
inference often relies on model-specific implementations.
Even when the model definition and trained weights are
available, efficient inference support may be missing.
We refer to the need for efficient inference on demand
without readily available inference implementations as
\textbf{\textit{ad hoc inference}}.

While ad hoc inference has long been part of the model
lifecycle, it is becoming increasingly important as
LLM architectures evolve.
Inference engines struggle to keep up with emerging
architectures, as evidenced by community requests and
third-party forks for models such as Differential
Transformers and looped
Transformers~\cite{vllm-diff-transformer,vllm-rlt}.
Meanwhile, previously supported architectures may lose
inference support, as exemplified by the removal of
Ouro from vLLM~\cite{deprecation-policy,remove-models,ouro,remove-ouro}.
Recent advances in coding agents further accelerate
architectural exploration~\cite{autoresearch,modded-nanogpt},
making it increasingly impractical to develop dedicated
inference implementations for every architectural variant.
Without efficient inference on demand, the availability
of inference support can become a bottleneck to model
development and adoption.

The fundamental challenge in supporting ad hoc inference
is the abstraction mismatch between training and inference
systems.
In training, developers specify the computation a model
performs over an input sequence, while frameworks provide
automatic differentiation~\cite{pytorch,megatron,fsdp,torchtitan}.
Efficient inference, however, requires specifying how
to perform this computation incrementally as the input
sequence grows, including what states to maintain and
how to update them.
Today, this transformation largely relies on manual
engineering.
Our analysis of 13 vLLM pull requests across 10 models
shows that supporting a new architecture requires modifying
hundreds or thousands of lines of runtime code
(\secref{subsec:abstraction_mismatch}).

Although training and inference require different
execution strategies, they share the same underlying
model computation.
This leads us to ask:
\textit{can we automatically derive an efficient inference
implementation from the model definition used for training?}
Existing systems have made progress towards this goal.
ML compilers~\cite{pytorch2,taso,tvm,ansor} optimize
the original forward computation but do not eliminate
redundant computation across generation steps.
Compatibility backends and streaming
libraries~\cite{transformers-backend,continual-inference,streaming-kws}
reduce the engineering effort but still require
inference-specific interfaces or supported modules.
Temporal compilers such as Tempo~\cite{tempo} automate
the optimization of temporal computations but require
developers to explicitly express temporal dependencies.
Thus, despite advances in automating inference execution,
developers still need to bridge the gap between training
and inference abstractions.

We present \textbf{\sysname}, a compiler and runtime
for \textbf{model-agnostic ad hoc inference}.
The key insight behind \sysname is that although
inference implementations vary substantially across
model architectures, the rules governing local incremental
computation can be expressed at the operator level.
By composing these rules across the full computation graph,
\sysname automatically derives both incremental execution
and whole-model state requirements from the original
forward pass.
Given an unmodified PyTorch model, an example input,
and a lightweight input contract, \sysname generates
an efficient inference implementation through three
stages.

\noindent\textbf{Incremental program synthesis.}
\sysname analyzes backward read demand, prefix stability,
and algebraic separability to determine what computation
is required for each new token, what historical results
remain valid, and when growing history can be compressed
into fixed-size recurrent states.
It composes these opportunities into an incremental program
while preserving the computational semantics of the
original model (\secref{sec:synthesis}).

\noindent\textbf{Automatic state management.}
Efficient inference requires determining not only how
states are updated but also how long they must be retained
and when they can be shared or reused across requests.
These properties depend on interactions across the entire
model rather than individual operators.
\sysname analyzes state producer--consumer dependencies
to automatically derive retention bounds, storage sharing,
and joint prefix recovery conditions
(\secref{sec:cache}).

\noindent\textbf{Inference engine integration.}
\sysname maps the generated computation and state
semantics onto existing inference infrastructure,
leveraging optimized kernels, paged memory management,
continuous batching, and distributed execution.
It supports a standalone executor as well as vLLM,
SGLang, and Transformers without requiring per-model
decoder code (\secref{sec:execution}).

We evaluate \sysname on nine models with diverse
architectures (\secref{sec:eval}).
For models without native vLLM support, \sysname enables
efficient inference without manual model integration,
improving throughput by up to $789.1\times$ over compiled
full-prefix execution and by up to $78.0\times$
over handwritten serial incremental decoders.
For models already supported by vLLM, \sysname achieves
$1.00\times$ native vLLM throughput on geometric average,
matching native vLLM across all six models.
On Qwen3-8B and hybrid LFM2-2.6B, the same compiled plans
match native vLLM across three GPU platforms and lower
directly to vLLM, SGLang, and HuggingFace Transformers,
tracking every native engine within 1\% on Qwen3-8B and
achieving $1.09\times$--$1.18\times$ native SGLang
throughput on LFM2-2.6B.
For all nine models, \sysname compiles an engine-ready
inference implementation in under 30~seconds.

\section{Background: Inference Across the LLM Lifecycle}
\label{sec:background}

While LLM inference is commonly associated with production
serving, it plays an important role throughout the model
lifecycle, from development to deployment.
The need for \textit{ad hoc inference} arises at each of
the following stages.

\noindent\textit{(1) Model development and pre-training.}
Researchers experiment with different architectural
choices~\cite{deepseek-v2,mamba,jamba} and evaluate
candidate models through generation-based
benchmarks~\cite{lm-eval}.
As architectures evolve, researchers may need to repeatedly
modify and validate inference implementations just to
evaluate successive model variants.
\noindent\textit{(2) Model post-training.}
Inference is no longer auxiliary to training:
reinforcement learning-based post-training frameworks
such as verl and SkyRL~\cite{verl,skyrl} alternate between
generating rollouts on an inference engine and updating
weights.
A working training implementation is thus insufficient ---
developers must establish efficient inference support
before post-training a new architecture at scale.
\noindent\textit{(3) Model release and deployment.}
A trained model is not automatically ready for efficient serving:
for major releases, model developers and inference engine developers
collaborate well ahead of release, investing substantial engineering
effort to ensure efficient inference is available on the day of
release (Day-0 support)~\cite{roadmap,model-development}.
Models without such dedicated investment must instead wait for
inference support to catch up---if it ever does.

\section{Motivation}
\label{sec:motivation}

While ad hoc inference has long been part of the model
lifecycle, the rapid evolution of LLM architectures makes
supporting it increasingly difficult.

\subsection{Inference Support Cannot Keep Pace with Model Evolution}
\label{subsec:model_evolution}

\noindent\textbf{New architectures are difficult to keep up with.}
As new model architectures continue to
emerge~\cite{linear-attention,deepseek-v2,mamba,jamba},
developers of inference engines such as vLLM and
SGLang~\cite{pagedattention,sglang} must decide which
architectures to support.
Supporting each new architecture requires engineering
effort to implement, optimize, and validate its inference
execution.
Given limited engineering resources, these engines often
prioritize major model releases, leaving many experimental
or less widely adopted architectures without timely support.

\noindent\textbf{Existing architectures are difficult to keep supporting.}
Maintaining inference support requires continued engineering
effort as inference engines evolve to accommodate new
architectures, hardware, and optimizations.
Consequently, older or less popular architectures may
receive limited support or be removed from inference
engines, even when inference demand persists.
For example, vLLM has introduced a model deprecation
policy~\cite{deprecation-policy} and removed support for
several previously supported architectures, including
Ouro~\cite{remove-models,remove-ouro}.

\noindent\textbf{Coding agents further exacerbate this mismatch.}
Coding agents enable researchers to rapidly implement,
modify, and explore model architectures.
For example, autoresearch~\cite{autoresearch} enables
agents to autonomously modify model and training code,
conducting approximately 100 experiments overnight.
As architectural exploration accelerates, inference
implementations may need to be adapted at a similar pace.
Moreover, many candidate architectures are short-lived,
leaving little opportunity to amortize the cost of
developing and validating their inference implementations.

\subsection{The Long-Standing Mismatch Between Training and Inference}
\label{subsec:abstraction_mismatch}

At the root of the difficulty in keeping inference support
up to date is a long-standing \textit{abstraction mismatch} between
training and inference systems.

\noindent\textbf{Training and inference operate on different
abstractions.}
Training frameworks allow developers to express a model as
a forward computation over a sequence of tokens, from which
they provide automatic differentiation and distributed
execution~\cite{pytorch,megatron,fsdp,torchtitan}.
Inference engines, on the other hand, execute concurrent
requests that generate tokens and terminate at different
times, maintaining persistent model states across generation
steps.
Supporting a model therefore requires exposing both its
incremental computation and state management semantics
to the inference engine.

\begin{figure}[t]
  \centering
  \includegraphics[width=\columnwidth]{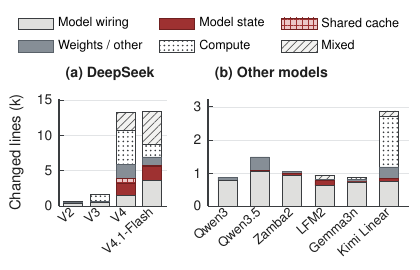}
  \caption{Runtime code changed (added and deleted lines,
  excluding tests, docs, and build files) across 13 initial
  model-support PRs for 10 models in vLLM, grouped by responsibility.
  Panels use different $y$-axis scales.
  \emph{Mixed} denotes files coupling computation with
  state handling.}
  \label{fig:model-integration}
\end{figure}

\noindent\textbf{Inference engines still require model-specific
engineering.}
Although modern inference engines provide general-purpose
mechanisms for optimized computation, memory management,
continuous batching, and distributed
execution~\cite{pagedattention,sglang,orca,flashattention,flashinfer},
developers must implement model-specific prefill and decode
computation, define persistent states, and integrate them
with these mechanisms.
Across 13 vLLM pull requests for 10 models
(Figure~\ref{fig:model-integration}), runtime changes
range from 700--2,900 lines to over 13,000 for
DeepSeek~V4 and V4.1-Flash, with 75\% in model wiring,
state management, and engine glue outside custom kernels
(\emph{Compute}).
This separation of model implementations persists even
in integrated training and inference workflows such as
verl and SkyRL~\cite{verl,skyrl}.

\subsection{Towards Model-Agnostic Inference}
\label{subsec:opportunities}

Rather than developing separate inference implementations
for each architecture, we seek to derive them directly
from the model definition used for training.
Our key observation is that, despite their different
abstractions, training and inference share the same
underlying model computation.
The semantics and dependencies of its operators determine
both incremental computation and inference state requirements.
Automatically deriving an efficient inference implementation
raises three technical challenges.

\noindent\textbf{Challenge 1: Automatically deriving incremental
computation (\secref{sec:synthesis}).}
Directly using the training forward pass for autoregressive
generation repeatedly processes the growing input sequence.
Table~\ref{tab:2} shows that, even with \texttt{torch.compile},
increasing the prompt length from 512 to 8,192 tokens reduces
full-prefix recomputation throughput by
a factor of 22.3
on Qwen3-8B and
a factor of 15.0
on LFM2-2.6B.
Existing ML compilers~\cite{pytorch2,taso,tvm,ansor}
optimize individual forward passes, while temporal compilers
such as Tempo~\cite{tempo} require explicitly expressed
temporal dependencies.

\begin{table}[t]
\centering
\caption{Full-prefix recomputation with \texttt{torch.compile} enabled on an RTX~5090 (BF16, $\text{batch}=1$, 8 GovReport prompts $\times$ 128 output tokens, median of three rounds). Even with
compilation, recomputing the growing prefix collapses throughput by
a factor of 15.0--22.3
from 512 to 8,192 tokens.}
\label{tab:2}
\footnotesize
\setlength{\tabcolsep}{4pt}
\begin{tabular*}{\columnwidth}{@{\extracolsep{\fill}}lrrrr@{}}
\toprule
\textbf{Model} & \textbf{Prompt} & \textbf{Latency (s)} & \textbf{Throughput (tokens/s)} & \textbf{vs.\ 512} \\
\midrule
Qwen3-8B  &   512 &    50.9 & 20.11 & $1.0\times$ \\
Qwen3-8B  & 2,048 &   194.0 &  5.28 & $0.26\times$ \\
Qwen3-8B  & 8,192 & 1,136.9 &  0.90 & $0.04\times$ \\
\midrule
LFM2-2.6B &   512 &    18.3 & 55.88 & $1.0\times$ \\
LFM2-2.6B & 2,048 &    62.5 & 16.39 & $0.29\times$ \\
LFM2-2.6B & 8,192 &   274.8 &  3.73 & $0.07\times$ \\
\bottomrule
\end{tabular*}
\end{table}

The challenge is to derive incremental computation directly
from the original model definition.
Different operators admit different forms of incremental
execution: token-wise operations process only new tokens,
while sequence-wise operations may reuse historical results
or maintain compact recurrent states.
These opportunities must be identified and composed while
preserving the original model semantics.

\noindent\textbf{Challenge 2: Automatically deriving and managing
inference states (\secref{sec:cache}).}
Beyond incremental computation, inference engines need to
know how long states must be retained and when they can
be shared or reused.
These properties vary across architectures: full attention
retains the entire KV history, sliding-window attention
requires only a bounded history, and recurrent architectures
may maintain compact states that cannot be directly
truncated to recover earlier prefixes.
Moreover, state requirements must be determined across
the entire model.
For example, when full and sliding-window attention share
KV states, retention must satisfy both consumers.

Existing state management systems~\cite{pagedattention,sglang,jenga,marconi}
require these properties to be specified.
The challenge is to derive them automatically by analyzing
how states are produced, consumed, and updated throughout
the incremental program.

\noindent\textbf{Challenge 3: Leveraging existing inference
infrastructure (\secref{sec:execution}).}
Efficient inference requires leveraging existing optimized
kernels, paged memory management, continuous batching,
and distributed execution~\cite{pagedattention,orca,sarathi,flashattention,flashinfer}.
However, these mechanisms impose specific requirements on
model execution and state representation.
For example, optimized attention kernels expect particular
tensor layouts, while paged memory management requires
state accesses to be mapped onto physical memory blocks.
The challenge is to map automatically derived computation
and state semantics onto these shared runtime mechanisms
without additional model-specific engineering.

\section{\sysname Overview}
\label{sec:overview}

\sysname synthesizes incremental inference programs directly from the full-sequence PyTorch \texttt{forward} used for training.
It takes an evaluation-mode model, an example input, and an \emph{input contract} specifying the time axis and admissible lengths.
From these inputs, \sysname derives per-step computation, persistent states, and state-management contracts for prefill and decode, while the caller controls sampling and stopping.
Under fixed weights and configuration, appending a token must match the source forward pass at the new position within our rules and guards.

\begin{figure*}[t]
\centering
\includegraphics[width=0.83\textwidth]{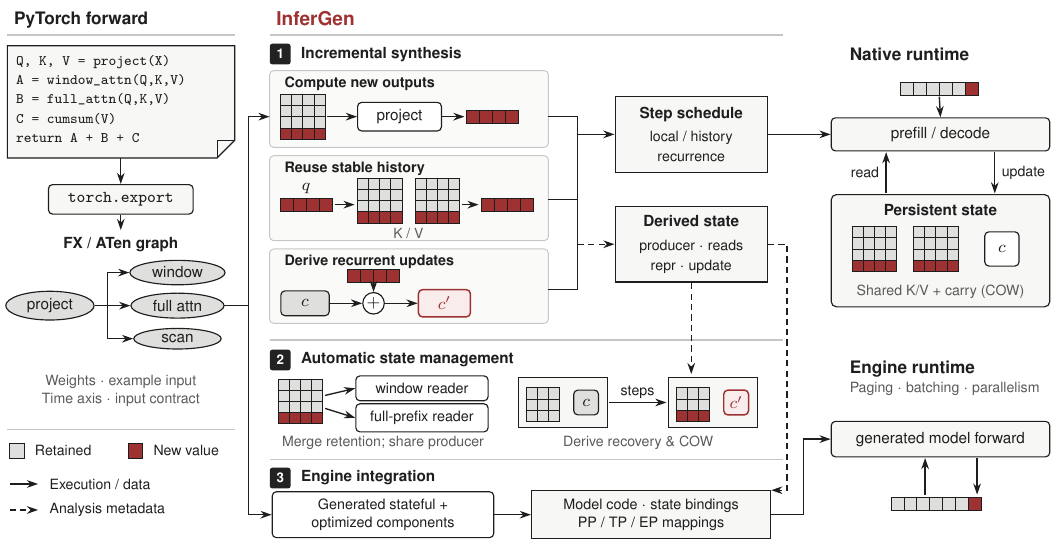}
\caption{\sysname compilation pipeline from an unmodified PyTorch \texttt{forward} captured via \texttt{torch.export}.
Solid arrows show execution flow and dashed arrows carry analysis metadata; the output projection is omitted.}
\label{fig:overview}
\end{figure*}

\subsection{System Architecture}
\label{subsec:overview-pipeline}

Figure~\ref{fig:overview} illustrates \sysname's three stages, which correspond to the three challenges in \secref{subsec:opportunities}.

\mypar{Graph synthesis (\secref{sec:synthesis}).}
\sysname captures ATen operators via \texttt{torch.export}~\cite{pytorch2} along with tensor metadata and guards, and propagates logical time coordinates along data dependencies.
At cross-token operations, it traces backward to extract a \emph{region}, a subgraph with explicit boundary inputs and outputs independent of module boundaries.
For each region, we compute backward read demands, verify boundary stability, and attempt symbolic rewrite into fixed-size recurrent state.

\mypar{State contracts (\secref{sec:cache}).}
Synthesis emits a step schedule and a state description that records each state's producer, representation, read range, and update law.
State analysis translates these dependencies into deterministic retention bounds, producer sharing, and joint prefix recovery contracts that update automatically whenever a topology changes.

\mypar{Execution backends (\secref{sec:execution}).}
Both backends share frontend analyses and emit runtime-specific layouts.
\emph{\sysname-native} interprets the step schedule over producer-keyed history banks, carries, and copy-on-write (COW) snapshots.
\emph{Engine lowering} emits a model class, explicit-state components, and weight mappings for vLLM~\cite{pagedattention}, SGLang~\cite{sglang}, and Transformers~\cite{transformers,transformers-backend}.
This path reuses each engine's batching, paging, CUDA graphs, optimized kernels, and collectives.

\subsection{Programming Interface}
\label{subsec:overview-interface}

In native mode, \texttt{synthesize\_forward} returns a stateful executor (shown for time axis $0$):

\noindent\begin{minipage}{\linewidth}
\begin{Verbatim}[fontsize=\scriptsize,frame=single,framesep=2.5pt,rulecolor=\color{black!25}]
prog = synthesize_forward(model, example, max_length=L)
prog.reset()
logits = prog.append(prompt, **options)       # prefill
logits = prog.append(next_token, **options)   # decode
\end{Verbatim}
\end{minipage}\smallskip

\noindent When safe incrementalization fails, \texttt{synthesize\_forward} reports a Replay fallback instead of emitting an invalid step.
\texttt{reset} clears to the empty prefix, \texttt{append} advances causal blocks identically to token-by-token execution, and \texttt{snapshot} and \texttt{restore} manage complete execution state.
In engine mode, the engine drives prefill, decode, and scheduling over the emitted model class.

\mypar{Running example.}
The source snippet in Figure~\ref{fig:overview} combines a shared QKV projection with sliding-window attention, full-prefix attention, and a value \texttt{cumsum}.
This topology exercises bounded windows as in LFM2~\cite{lfm2}, cross-consumer KV sharing as in Gemma3n~\cite{gemma3n}, and fixed-size carries as in Qwen3.5~\cite{qwen35} and Zamba2~\cite{zamba2}, all without cache code.
On each step, \sysname projects only $q,k,v$, serves both attention branches from one shared KV bank, and advances accumulator $c$.
If we remove full attention, KV retention shrinks to width $w$.
As long as \texttt{cumsum} remains, joint prefix recovery is restricted to saved checkpoints even though KV is truncatable.

\section{Incremental Program Synthesis}
\label{sec:synthesis}

Let $F_e$ denote the source \texttt{forward} under fixed weights, buffers, and configuration $e$, and let $p = x_{1:t}$ be the committed prefix of length $t \ge 1$.
From an empty-prefix initial state $S_0$, an incremental program implements
\[
 (y_t, S_t) = \operatorname{step}(x_t, S_{t-1}), \qquad y_t = F_e(x_{1:t})[t],
\]
where persistent state $S_t$ is a typed collection of (i) \emph{history banks} storing prefix-stable slices of boundary tensors from positions $1,\dots,t$ and (ii) \emph{recurrent carries} and synthesized summaries capturing fixed-size aggregates over $x_{1:t}$.
Simply slicing inputs to $x_t$ drops cross-token dependencies, while re-evaluating $F_e(x_{1:t})$ repeats prior work.

\sysname synthesizes per-step computation and $S_t$ in one compositional pass.
In dependency order, it emits current-row calls for token-local nodes and explicit transitions for captured scans.
At cross-token operations, it defers intermediate nodes until a temporal contraction, extracts the intervening region, tries algebraic compression into fixed-size state,
and otherwise emits demand-driven history evaluation over stable boundaries.
Every rule satisfies four obligations: \emph{demand sufficiency}, \emph{region equivalence}, \emph{conservative prefix stability}, and (for summaries) \emph{update invariance}.

\subsection{Deriving Demand-Driven History}
\label{subsec:4-1}

\mypar{Backward read demand.}
\sysname propagates logical token coordinates from the input contract's time axis across slices, reshapes, and transposes, retaining each ATen node's operator, shape, dtype, and guards.
We separate token-local projections such as $XW$ from cross-token coupling such as attention scores $QK^{\mathsf T}$ by operator semantics, not layer names.
To compute only the newest output row $y_t = Y[t]$ of $Y = F_e(x_{1:t})$, \sysname propagates demanded index sets $\mathcal{I}$ backward.
Pointwise ops preserve $\mathcal{I}$, broadcasts map to the broadcast operand, reductions expand the reduced axis, and matrix multiplication $A_1 A_2$ maps demanded output slice $[I,J]$ to $A_1[I,:]$ and $A_2[:,J]$.
For the running example's full-attention branch $B$, backward traversal across the output projection, branch sum, weighted value sum, softmax, and score product yields the step-$t$ output row
\[
 B_t = \operatorname{softmax}\!\bigl(q_t K_{1:t}^{\mathsf T} + m_t\bigr) V_{1:t},
\]
which computes a single score row from current query row $q_t$ with any scale factor absorbed, key and value history $K_{1:t}, V_{1:t}$, and query-$t$ mask $m_t$.
A window mask of width $w$ narrows KV reads to $[\max(1, t-w+1), t]$.
At runtime, a native history region binds current inputs and history banks at its boundary, evaluates only demanded slices with source operators, and memoizes repeated slice evaluations within a step.

\mypar{Prefix stability.}
Demand identifies \emph{what} to read, not whether earlier rows remain valid.
Let $\mathrm{Val}_v(p)$ denote node $v$'s full-sequence tensor on prefix $p$.
Position $i \le t$ is \emph{prefix-stable} if $\mathrm{Val}_v(x_{1:t+1})[i] = \mathrm{Val}_v(x_{1:t})[i]$.
Stability propagates forward under fixed $e$.
Token-wise projections and feature-axis norms preserve stable rows.
For temporal contractions such as attention, stability is not assumed by layer type.
Instead, \sysname proves from the mask subgraph that appended future keys hit an absorbing neutral element ($-\infty$ before softmax and $0$ weights before matrix multiplication with finite $V$), preserving prior query rows whenever prior KV remain stable.
By contrast, normalization using prefix-wide statistics shifts all old rows and disqualifies caching downstream KV.
We keep approximations strictly one-sided by over-approximating demand and under-approximating stability.
Only certified stable tensors persist across steps.

When a slice narrows to a suffix of length $w$, local indices also shift.
This shift preserves relative distances $t-j$ to any historical position $j \le t$, but turns an absolute position embedding at $t-w+1$ into position $0$.
\sysname checks position expressions before renumbering.
Where shift invariance cannot be proven, it retains original logical coordinates and enforces capture guards on reuse.

\subsection{Compressing History into Recurrent State}
\label{subsec:4-2}

Demand-driven history avoids old-query recomputation but still reads $O(t)$ history for full contractions.
When historical contributions separate into fixed-size aggregates, \sysname synthesizes \emph{summary states}.

\mypar{Algebraic factorization.}
Consider a causal contraction $o_t = \sum_{j=1}^{t} \kappa(q_t, k_j) v_j$.
When its scalar weight factors as $\kappa(q,k) = \sum_{r=1}^{R} a_r(q) b_r(k)$ with fixed rank $R$, scalar factors $a_r, b_r$, and prefix-stable $k_j, v_j$, \sysname emits zero-initialized accumulators
\[
 s_{r,0} = 0, \quad s_{r,t} = s_{r,t-1} + b_r(k_t) v_t, \quad o_t = \sum_{r=1}^{R} a_r(q_t) s_{r,t}.
\]
To automate this rewrite for linear attention~\cite{linear-attention}, \sysname traces backward to available boundaries, classifies symbols by whether they depend on query $t$, history $j$, or constants, factors query-independent terms, merges identical history factors, and verifies via SymPy~\cite{sympy} that reconstructed minus source simplifies to zero.
Normalized kernels emit an additional denominator accumulator.
On failure, instability, or budget exhaustion, the region falls back to demand-driven history.

For matrices $Q,K \in \mathbb{R}^{t \times d}$ and $V \in \mathbb{R}^{t \times m}$ with transposed rows $q_i, k_i \in \mathbb{R}^{d}, v_i \in \mathbb{R}^{m}$ and weight $1 + q_t^{\mathsf T}k_j$, \sysname derives zero-initialized summaries $z_t \in \mathbb{R}^{m}$ and $M_t \in \mathbb{R}^{d \times m}$ with updates $z_t = z_{t-1} + v_t$, $M_t = M_{t-1} + k_t v_t^{\mathsf T}$, and output $o_t = z_t + M_t^{\mathsf T} q_t$.
This summary stores $m + dm$ elements independent of $t$.
General softmax attention is non-separable and stays on KV history.

\mypar{Explicit recurrences.}
When the source provides a scan such as \texttt{cumsum} or an explicit tensor loop, as in SSMs~\cite{mamba} and looped-depth models like Ouro~\cite{ouro}, capture extracts fixed-shape, fixed-dtype loop-carried tensors and initial values and converts loop-indexed reads into current-row parameters.
Table~\ref{tab:3} summarizes the rule families and applicability checks.

\begin{table*}[t]
\centering
\caption{Local incrementalization rules, persistent states, and soundness obligations. Computation dependence determines whether history is needed; algebraic or explicit recurrence structure determines whether that history compresses into fixed-size state.}
\label{tab:3}
\footnotesize
\begin{tabularx}{\textwidth}{@{}>{\hsize=1.08\hsize\linewidth=\hsize\raggedright\arraybackslash}X>{\hsize=0.88\hsize\linewidth=\hsize\raggedright\arraybackslash}X>{\hsize=0.94\hsize\linewidth=\hsize\raggedright\arraybackslash}X>{\hsize=1.10\hsize\linewidth=\hsize\raggedright\arraybackslash}X@{}}
\toprule
\textbf{Source computation} &
\textbf{Per-step work} &
\textbf{Persistent state} &
\textbf{Applicability conditions} \\
\midrule
Token-wise op or token-preserving reindex &
Current row only &
None &
No cross-token reads; valid logical coordinate map \\
\addlinespace[2pt]
Causal convolution or sliding-window op &
Window required by new output &
Trailing $w$ historical rows &
Valid window bounds; prefix-stable boundary inputs \\
\addlinespace[2pt]
Prefix scan or explicit tensor recurrence &
Accumulator update or loop body &
Fixed-size carry tensors &
Fixed carry shape/dtype; initial values and update match source \\
\addlinespace[2pt]
Separable causal contraction &
Update summaries; reconstruct output &
Fixed-size summary accumulators &
Valid query/history factorization, SymPy check, stable inputs \\
\addlinespace[2pt]
General causal history region &
Demand-driven subgraph for new row &
Demanded boundary slices &
Complete backward read range; prefix-stable reused boundary \\
\bottomrule
\end{tabularx}
\end{table*}

\subsection{Composing Incremental Step Programs}
\label{subsec:4-3}

\sysname integrates local ops, scans, summaries, and history regions in one forward pass (\texttt{BuildStep}) that absorbs unconvertible cross-token ops on demand:

\noindent\begin{minipage}{\linewidth}
\begin{Verbatim}[fontsize=\scriptsize,frame=single,framesep=2.5pt,rulecolor=\color{black!25}]
BuildStep(F, contract):
  G <- capture(F); propagate time coords & guards
  avail <- {current token, constants}
  P <- []; D <- {}
  for v in topo_order(G):
    if token_local(v) and operands(v) subset of avail:
      e <- emit_local_op(v, avail)
    elif has_explicit_recurrence(v):
      e <- emit_scan_or_loop_transition(v, avail)
    elif is_temporal_contraction(v):
      H <- trace_backward(v, stop_at=avail)
      e <- try_recurrent_factorization(H) or emit_history(H)
      verify_boundary_reads_and_stability(e)
    else:
      continue  # deferred until downstream contraction
    check_guards(e, contract)
    P.append(e); D.register(e)
    avail[v] <- e.current_output
  require requested_outputs(G) subset of avail
  return (P, D)
\end{Verbatim}
\end{minipage}\smallskip

\begin{figure*}[t]
\centering
\includegraphics[width=0.84\textwidth]{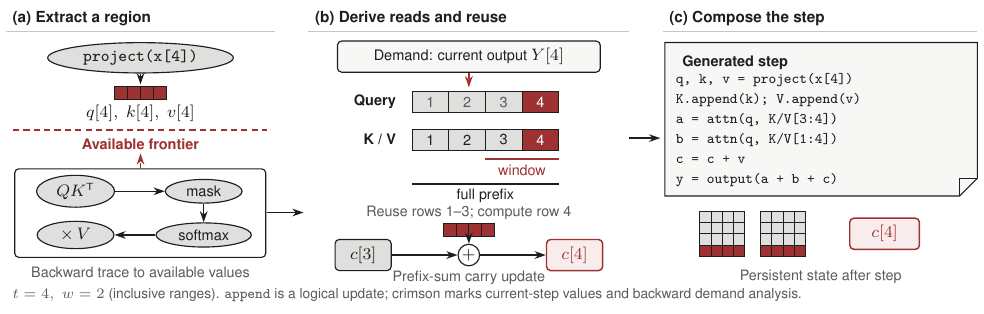}
\caption{Composing the step at $t=4$ ($w=2$): (a)~extracting the attention region back to the available frontier; (b)~backward demand reads and prefix-sum carry update; (c)~persistent KV and $c[4]$.}
\label{fig:step-synthesis}
\end{figure*}

Intermediate tensors such as $QK^{\mathsf T}$, masks, and softmax outputs are deferred until a contraction traces back to \texttt{avail}, so both attention branches in Figure~\ref{fig:step-synthesis} share the same KV producer.
Guard failures or missing outputs reject synthesis and fall back to Replay.

\mypar{Incremental soundness.}
Let $p \Vert x$ append token $x$ to prefix $p$, and let $\mathrm{Inv}(S, p)$ assert that all persistent states in $S$ match committed prefix $p$ with exact stable history $\mathrm{Val}_v(p)$ and valid recurrent carries and summaries.
Under exact arithmetic, valid guards, and the four rule obligations, each step $(y, S') = \operatorname{step}(x, S)$ maintains
\[
 \mathrm{Inv}(S, p) \;\Longrightarrow\; y = F_e(p \Vert x)[|p|+1] \;\land\; \mathrm{Inv}(S', p \Vert x)
\]
by DAG induction within a step and temporal induction from $\mathrm{Inv}(S_0, \emptyset)$.
Multi-token causal blocks during prefill or chunked prefill match token-by-token folding: block scans add the prior carry, and block attention reads prior KV while masking intra-block future tokens.
Native \texttt{append} commits atomically and rolls back on exception, while lowered components batch prefill directly.
Under BF16 and FP16 execution, algebraic rewrites and fused kernels introduce standard floating-point non-associativity while preserving discrete mask, coordinate, and state-ownership semantics.

\section{Deriving Engine State Contracts}
\label{sec:cache}

A synthesized step specifies \emph{how} states update, but not \emph{how long} rows must survive, \emph{which} consumers can share storage, or \emph{where} another request can resume.
We derive retention bounds, producer sharing, prefix-recovery contracts, and COW isolation directly from the state description $D$,
separating deterministic state semantics from cache replacement policy tuning.

\subsection{Producer-Keyed State Retention}
\label{subsec:5-1}

\sysname groups history banks by \emph{(source producer, logical coordinate system)}.
For committed prefix length $t$, each consumer's read demand
requires $\min(1,t)$ rows for newest-only reads, $\min(w,t)$ for a window of width $w$, or $t$ for full-prefix reads.
Consumers reading the same producer in compatible coordinates merge by union so that the widest suffix covers all of them.
Sharing keys on the \emph{produced tensor node}, not shared weights, so two projections using identical weights on different inputs stay distinct.

\begin{figure}[t]
\centering
\includegraphics[width=\columnwidth]{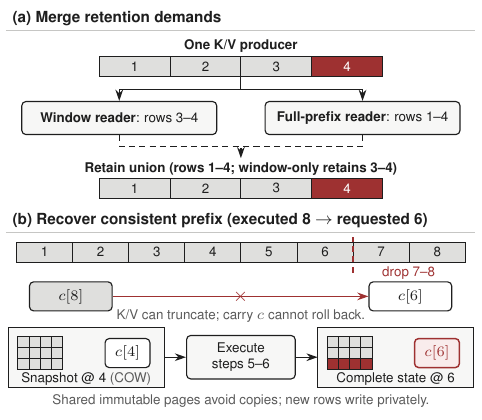}
\caption{State retention and prefix recovery on the running example: (a)~shared KV retains the union of consumer ranges; (b)~heterogeneous recovery restores COW snapshot~4 and replays steps 5--6.}
\label{fig:state-recovery}
\end{figure}

In Figure~\ref{fig:state-recovery}(a), both attention branches append once to a shared KV bank and slice their ranges.
If the model drops full attention, the bank immediately evicts rows older than $w$.
Operands proven to read only the newest row are served via zero-stride views without materializing history.

Retention and sharing provide orthogonal savings.
\emph{On-demand retention} bounds local-window state such as LFM2 short convolutions to $O(w)$ instead of $O(t)$.
In parallel, \emph{producer sharing} eliminates duplicate physical copies across branches or layers such as Gemma3n cross-layer KV sharing, which increases active concurrency under fixed memory budgets.

\subsection{Joint Prefix Recoverability}
\label{subsec:5-2}

Prefix reuse restores complete state after a shared prompt prefix, but heterogeneous states discard history differently.
In Figure~\ref{fig:state-recovery}(b), a prior request reached token 8 and a new request shares prefix 6.
Stable KV can truncate to 6 rows, but accumulator $c[8]$ already includes tokens 7--8 and cannot roll back by changing a length counter.
A KV-only restore would desynchronize the branches.
Instead, the runtime restores snapshot 4 for both KV and $c[4]$ and executes steps 5--6.

From $D$, we classify each persistent state $S_i$ in $S = \{S_i\}$ by representation, retention, and update law to obtain its set of directly recoverable prefix lengths $R_i(S_i) \subseteq \mathbb{Z}_{\ge 0}$ without extra model compute, summarized in Table~\ref{tab:4} (always including $0$ via \texttt{reset}).
Complete stable history supports arbitrary prefix truncation.
Latest-only carries and conservatively tracked sliding windows recover only at saved snapshots, and closed-block contracts restrict recovery to block boundaries.
To preserve $\mathrm{Inv}(S,p)$ across all states, we intersect their recoverable sets:
\[
 \mathcal{R}(S) = \bigcap_{i} R_i(S_i).
\]
Topology edits update $\mathcal{R}(S)$ automatically.
Adding one carry narrows $\mathcal{R}(S)$ to discrete snapshots, and removing it restores truncation.

\begin{table}[t]
\centering
\caption{Direct prefix recoverability by state representation.
A hybrid program intersects $R_i(S_i)$ across all required states; returning the target output without compute additionally requires a saved output.}
\label{tab:4}
\footnotesize
\setlength{\tabcolsep}{3.0pt}
\begin{tabularx}{\columnwidth}{@{}>{\hsize=0.82\hsize\linewidth=\hsize\raggedright\arraybackslash}X>{\hsize=0.88\hsize\linewidth=\hsize\raggedright\arraybackslash}X>{\hsize=1.30\hsize\linewidth=\hsize\raggedright\arraybackslash}X@{}}
\toprule
\textbf{State kind} &
\textbf{Recoverable $R_i(S_i)$} &
\textbf{Reaching target prefix $t$} \\
\midrule
Complete stable history &
Any shorter prefix within committed length &
Truncate to $t$ (or $t{-}1$ and step $t$ if output unsaved) \\
\addlinespace[2pt]
Carry, summary, or bounded window &
Saved snapshot positions only &
Restore an earlier matching snapshot and step forward, or prefill \\
\addlinespace[2pt]
Closed-block stable history &
Contract-permitted block boundaries &
Restore a legal block boundary and execute remaining blocks \\
\bottomrule
\end{tabularx}
\end{table}

A hit for target prefix $p$ of length $t$ requires matching tokens, weights, positions, and configuration.
An \emph{exact hit}, where $t \in \mathcal{R}(S)$ with a saved output, returns state and output directly.
Because truncating a longer history leaves the longer prefix's output, token-step programs without a saved output at $t$ truncate to $t-1$ if $t-1 \in \mathcal{R}(S)$ and execute token $t$.
More generally, hybrid programs restore the latest legal snapshot $r \in \mathcal{R}(S)$ with $r < t$ and replay suffix $p_{r+1:t}$.

\subsection{Copy-on-Write State Isolation}
\label{subsec:5-3}

\mypar{Reference-counted snapshots.}
We refer to constructing state at a target prefix via snapshot load, truncation, or suffix replay as \emph{state materialization}.
Deep copies of large history banks on every restore or fork would erode prefill savings.
To avoid these copies, \sysname decouples logical ownership from physical buffers via reference-counted \emph{copy-on-write}.
Snapshots hold immutable handles to committed history blocks and carries.
When a request forks, it shares read-only blocks by incrementing refcounts with zero copying, allocates private copies only on mutations to a carry or trailing block, and restores refcounts on exception.

\mypar{Policy boundary.}
\sysname does not hard-code eviction heuristics.
Instead, it exports retention bounds, producer sharing, and $\mathcal{R}(S)$ as explicit metadata for engine prefix caches~\cite{pagedattention,sglang} and heterogeneous managers~\cite{jenga,marconi}.
A prefix is registered only when all constituent pages and checkpoints are resident and invalidated if any is evicted.

\section{Lowering to Inference Engines}
\label{sec:execution}

\emph{\sysname-native} executes the synthesized schedule directly over producer-keyed banks, carries, and COW snapshots.
Serving workloads, however, rely on engine facilities such as continuous batching, paged memory, CUDA graphs, chunked prefill, optimized kernels, and collectives.
\emph{Engine lowering} emits a backend model class, explicit-state components, and a weight loader to address three integration problems: safe component substitution, request-keyed state binding, and distributed execution interfaces.

\begin{figure}[t]
\centering
\includegraphics[width=\columnwidth]{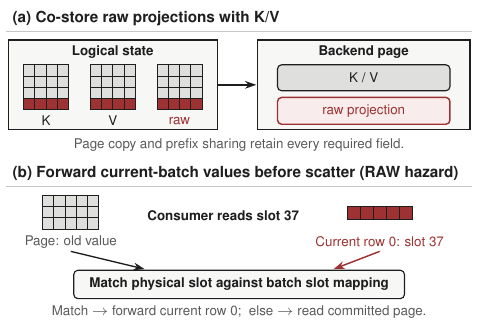}
\caption{Request-state binding in engine lowering: (a)~co-storing raw projections with KV in one page; (b)~forwarding current-batch projections to resolve pre-scatter RAW hazards.}
\label{fig:engine-integration}
\end{figure}

\subsection{Lowering Regions with Kernel Substitution}
\label{subsec:6-1}

\mypar{Generic lowering.}
Cross-token regions
lower to two explicit-state component kinds.
For captured scans and summaries, we extract initial values, carry shapes and dtypes, and transition bodies into \emph{recurrence components}.
For history regions, \sysname propagates output-row demand backward and hoists slices before matmuls and pointwise ops into standalone \emph{history components} that compute only requested query rows with preserved coordinates and masks.

\mypar{Kernel substitution.}
\sysname substitutes both \emph{stateful regions} (SDPA attention, short-convolution, and recurrence kernels) and \emph{stateless regions} (RMSNorm, RoPE, fused SwiGLU MLPs, and MoE layers) only when three conditions hold:
(1)~\emph{computational equivalence}, matching canonicalized operator roles, constants, parameter bindings, positions, scale, window, and softcap;
(2)~\emph{live boundary preservation}, rejecting in-place fusion (e.g., norm-plus-residual) if an external branch reads the unmodified input; and
(3)~\emph{prefill--decode state agreement}, pairing adapters that leave identical state after any prefix.
The emitted \texttt{forward} connects substituted and generic components in source order through the vocabulary projection.

\subsection{Binding Logical States to Paged Memory}
\label{subsec:6-2}

\mypar{Logical addressing.}
Backends map state contracts
to physical operations such as cursor rewind or slicing for complete history, exact checkpoints for carries, and eviction-aware page coverage checks before prefix sharing.
Because batching reorders rows and paging scatters blocks, \sysname identifies state by \emph{(producer, request, token position)} and resolves addresses via block tables and slot mappings.
For page size $b$ and zero-based position $\tau = t - 1$, logical position $\tau$ maps to block $\lfloor \tau/b \rfloor$ and offset $\tau \bmod b$.
Consumers of one producer share physical pages where the backend supports that mapping.

\mypar{Raw-projection co-storage.}
Novel topologies can require intermediates absent from final KV.
Short convolutions and local-history mixers such as LFM2 and Smear read earlier \emph{raw projections} before history mixing.
The \emph{history-projection} path co-stores required raw projections alongside KV in the same page (Figure~\ref{fig:engine-integration}(a)) so copying and prefix sharing preserve full dependencies.

\mypar{Read-after-write forwarding.}
A read-after-write (RAW) hazard occurs when a consumer reads a page before current-batch projections scatter (Figure~\ref{fig:engine-integration}(b)).
The backend computes current raw projections first and checks requested slots against the batch mapping: if slot~37 maps to batch row~0, it forwards row~0 directly instead of reading the committed page, then scatters KV and raw projections in component order.
Engine refcounting and COW~\cite{pagedattention} isolate concurrent requests while keeping every component aligned to the same committed prefix.

\subsection{Supporting Distributed Execution}
\label{subsec:6-3}

Given a parallel configuration, \sysname derives interfaces and weight mappings and delegates collectives to the engine without searching plans.
For \emph{pipeline parallelism (PP)}, we collect all values live across a stage cut, including independent residual streams, into stage signatures and transport descriptors.
For \emph{tensor parallelism (TP)}, QKV weights bind to merged column-parallel shards partitioned by head configuration and output projections bind to row-parallel shards, with the weight loader reusing the same shard map.
For \emph{expert parallelism (EP)} on MoE layers such as Qwen3-30B-A3B,
matching softmax and top-$k$ routers and SwiGLU experts map to engine expert partitions and dispatch after validating shapes, head counts, and state layouts.

\subsection{Implementation}
\label{subsec:6-4}

We implement \sysname on PyTorch FX and ATen~\cite{pytorch,pytorch2} and SymPy~\cite{sympy}, with lowering backends for Transformers~\cite{transformers,transformers-backend}, vLLM~\cite{pagedattention}, and SGLang~\cite{sglang} plus equation-matched templates for certified recurrences.
New architectures built from standard ATen primitives require no new rules; only opaque custom primitives require a PyTorch decomposition or rule registration, while binding an optimized kernel on an existing boundary requires only a reference pattern and mapping.
Bidirectional intra-block dependencies use a \emph{closed-block} contract that recovers at block boundaries, and loop capture requires fixed-shape, fixed-dtype carries.

With zero architecture-name dispatch, a pure-ATen FP32 fixture sweep across all 186 HuggingFace Transformers~5.22.2 families rejects the 3 non-causal models, derives incremental plans for 149 of 183 causal families (31 \texttt{Replay} on 24 recurrent and 7 dynamic-flow models, plus 3 block or recompute), and matches full-sequence \texttt{forward} logits step-by-step within $10^{-4}$ relative error ($1.19\times 10^{-7}$ median on derived plans).
We used coding agents to assist in implementing and testing \sysname, while the authors designed the system and verified all code and results.

\section{Evaluation}
\label{sec:eval}

We evaluate \sysname across nine models, three workloads, three GPU generations, and three serving engines.
Across six mature topologies, \sysname-vLLM matches hand-tuned native vLLM ($1.00\times$ geometric mean) with zero model-specific engine code; across three unsupported architectures, it outperforms full-prefix recomputation by up to $337.4\times$ on vLLM ($789.1\times$ on \sysname-native) and beats compiled handwritten decoders (\secref{sec:eval-e2e}).
We then isolate each compiler and state mechanism (\secref{sec:eval-ablation}), verify GPU and backend portability (\secref{sec:eval-portability}), and measure cold compilation cost (\secref{sec:eval-compile}).

\subsection{Experimental Setup}
\label{sec:eval-setup}

\begin{table}[t]
\centering
\caption{Evaluated models spanning six mature engine-supported topologies and three new and long-tail architectures.}
\label{tab:eval-models}
\footnotesize
\setlength{\tabcolsep}{3.5pt}
\begin{tabularx}{\columnwidth}{@{}l Y c@{}}
\toprule
\textbf{Model} & \textbf{Key mechanisms} & \textbf{TP} \\
\midrule
\multicolumn{3}{@{}l}{\textit{Mature engine-supported (baseline: native vLLM)}} \\
Qwen3-8B~\cite{qwen3}          & Dense attention                       & 1 \\
Qwen3-30B-A3B~\cite{qwen3}     & MoE                                   & 4 \\
Qwen3.5-4B~\cite{qwen35}       & Gated-delta linear + full attn (text) & 1 \\
Zamba2-2.7B~\cite{zamba2}      & Hybrid SSM + attention                & 1 \\
LFM2-2.6B~\cite{lfm2}          & Short conv + attention                & 1 \\
Gemma3n-E2B~\cite{gemma3n}     & Cross-layer KV sharing (text)         & 1 \\
\midrule
\multicolumn{3}{@{}l}{\textit{New / long-tail (baselines: recompute, handwritten)}} \\
Ouro-2.6B~\cite{ouro}          & Looped Transformer (4 loops)          & 1 \\
NanoGPT~\#41~\cite{modded-nanogpt} & Smear, value emb., gated window   & 1 \\
NanoGPT~\#85~\cite{modded-nanogpt} & MUDD + dynamically composable attn & 1 \\
\bottomrule
\end{tabularx}
\end{table}

\begin{figure*}[t]
  \centering
  \includegraphics[width=0.98\textwidth]{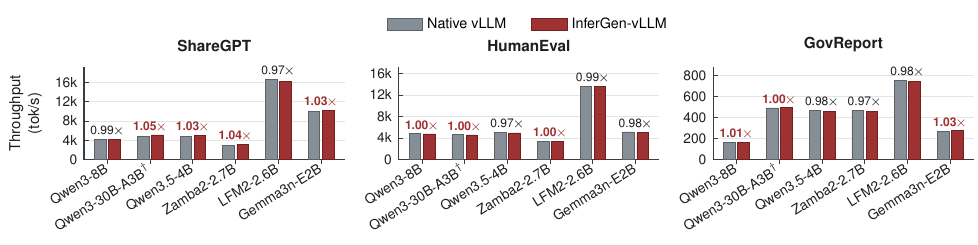}
  \caption{End-to-end output throughput of \sysname-vLLM vs.\ native vLLM across six mature models on RTX~5090 ($^\dagger\text{TP}=4$).
  Labels above each pair give the \sysname-vLLM to native vLLM ratio.}
  \label{fig:e2e-native}
\end{figure*}

\begin{figure*}[t]
  \centering
  \includegraphics[width=0.98\textwidth]{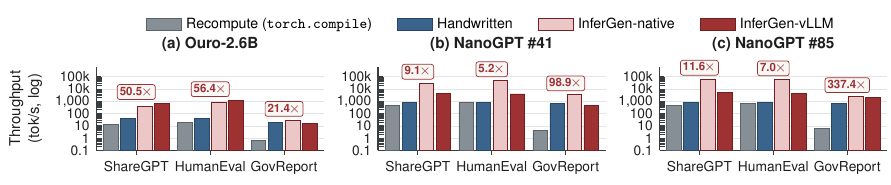}
  \caption{End-to-end output throughput (log scale) on unsupported models on RTX~5090 comparing \texttt{torch.compile} recomputation, handwritten decoders, \sysname-native, and \sysname-vLLM; badges show \sysname-vLLM speedup over recomputation ($\ge 5\times$).}
  \label{fig:e2e-new}
\end{figure*}

\mypar{Models and baselines.}
Table~\ref{tab:eval-models} summarizes our nine models.
The six mature models span diverse attention, MoE, linear-attention, SSM, short-convolution, and KV-sharing topologies that native vLLM~\cite{pagedattention} implements by hand, isolating automatic-lowering overhead.
The three unsupported models test zero-code deployment from unmodified \texttt{forward} passes, including two training-only Modded-NanoGPT records (\#41 and \#85, 44 iterations apart) whose cross-token dependencies evolve from Smear and gated heterogeneous windows to MUDD mixing and dynamically composable attention with no new rules or adapters.
Baselines are \texttt{torch.compile} SDPA recomputation (final-position logits only) and compiled handwritten SDPA decoders (authors' for Ouro-2.6B; source-derived for NanoGPT).

\begin{figure*}[t]
  \centering
  \includegraphics[width=0.95\textwidth]{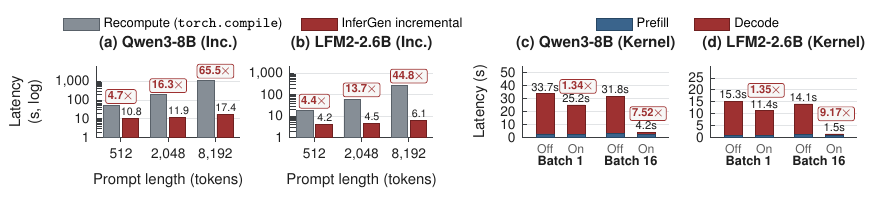}
  \caption{Compute-path ablations (128 output tokens): (a--b)~$\text{batch}=1$ latency (8 GovReport prompts) for \texttt{torch.compile} recomputation vs.\ incremental execution; (c--d)~vLLM eager latency with engine kernel mapping Off vs.\ On (16 prompts, len.\ 2,048, no prefix cache).}
  \label{fig:ablation-compute}
\end{figure*}

\mypar{Workloads and testbed.}
We evaluate three datasets covering decode-heavy and prefill-heavy regimes: ShareGPT~\cite{sharegpt} with 256 conversational prompts up to 512 output tokens, HumanEval~\cite{humaneval} with 164 code prompts up to 256 tokens, and GovReport~\cite{govreport} with 64 long documents up to 256 tokens.
Every system runs on identical pretokenized prompts with greedy decoding, EOS stopping, and a 16,384-token context cap.
Main experiments use 32~GB NVIDIA RTX~5090 GPUs in BF16 (source dtypes for recurrent states) on PyTorch~2.14, Transformers~5.20, and vLLM~0.32.
Both vLLM paths share identical budgets and settings: CUDA graphs, chunked prefill, and prefix caching up to 8,192 batched tokens, 128 sequences, and 90\% memory.
Recompute and serial research decoders lack continuous batching ($\text{batch}=1$; Figure~\ref{fig:ablation-compute}(a--b) isolates matched $\text{batch}=1$ gains), while \sysname-native batches dynamically within GPU memory.
After clearing caches and one warmup pass, we report median output throughput ($\text{output tokens}/\text{wall time}$) over three timed rounds, excluding loading, tokenization, and compilation.

\subsection{End-to-End Performance}
\label{sec:eval-e2e}

\mypar{Engine-supported models.}
Figure~\ref{fig:e2e-native} compares \sysname-vLLM with native vLLM across all 18 model--workload pairs.
Across the entire suite, \sysname-vLLM reaches $1.00\times$ geometric-mean throughput ($0.97\times$--$1.05\times$), with every individual model landing within 2\% of hand-tuned native vLLM, including four-way tensor-parallel MoE Qwen3-30B-A3B ($1.02\times$).
This parity holds across structurally distinct families because \sysname cleanly separates stateless operators from stateful transitions and binds both directly to vLLM's own fused kernels, paged state pools, and CUDA graphs.
Once lowered, steady-state GPU execution matches a handwritten decoder without per-model code.

\mypar{Unsupported architectures.}
Figure~\ref{fig:e2e-new} evaluates the three unsupported architectures across all workloads.
Because \sysname eliminates quadratic full-prefix recomputation, \sysname-vLLM speeds up inference by $5.2\times$--$337.4\times$ over compiled recomputation, with the largest margins on long-document GovReport.
Lowering directly into vLLM also brings continuous batching and paged memory management to research architectures that only ship serial decoders.
As a result, \sysname-vLLM outperforms compiled handwritten decoders by up to $29.6\times$ on Ouro-2.6B and by $3.5\times$--$6.1\times$ across all workloads on NanoGPT~\#85.

Two regimes in Figure~\ref{fig:e2e-new} also highlight why \sysname supports both production serving engines and a lightweight native executor.
First, on long-context GovReport, Ouro-2.6B's 96 looped KV histories (four loops across 24 layers) and NanoGPT~\#41's gated-window history pools inflate per-sequence memory and cap vLLM's active batch size, so \sysname-vLLM dips to $0.82\times$ and $0.65\times$ of the serial handwritten decoder.
Second, on tiny 124M-parameter NanoGPT models, vLLM's scheduling and block-management overhead becomes visible relative to per-step GPU compute.
In both regimes, batched \sysname-native avoids serving-engine orchestration while batching within GPU memory; it beats the handwritten decoders across every workload by up to $78.0\times$ and reaches up to $789.1\times$ over recomputation.

\subsection{Ablation Studies}
\label{sec:eval-ablation}\label{sec:eval-inc-kernel}\label{sec:eval-state}

We isolate each compiler and state-management mechanism one at a time on representative dense and hybrid models with output length fixed to 128 tokens.

\begin{figure}[t]
  \centering
  \includegraphics[width=\columnwidth]{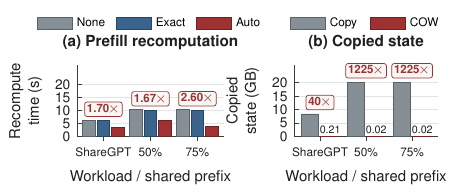}
  \caption{Prefix recovery and COW on native Qwen3-8B (32 three-turn ShareGPT sessions and 64 2,048-token requests, 8~GiB budget): (a)~prefill recomputation; (b)~copied state.}
  \label{fig:ablation-prefix}
\end{figure}

\begin{figure*}[t]
  \centering
  \includegraphics[width=0.95\textwidth]{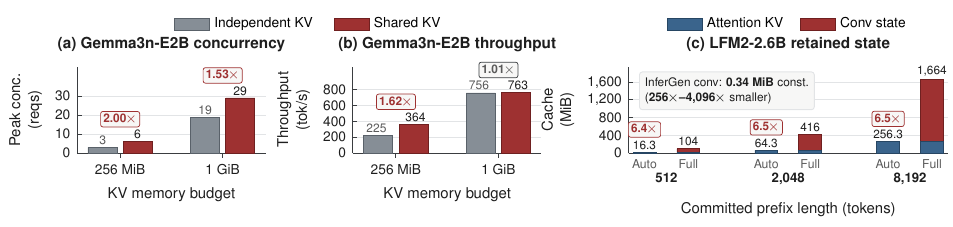}
  \caption{State-management ablations: (a--b)~Gemma3n-E2B concurrency and throughput (32 2,048-token prompts, 128 output tokens, BF16) with independent vs.\ shared KV pages; (c)~LFM2-2.6B cache under derived $O(w)$ (Auto) vs.\ full history (Full).}
  \label{fig:ablation-state}
\end{figure*}

\mypar{Incremental execution and engine kernel mapping.}
In Figure~\ref{fig:ablation-compute}(a--b), incrementalization removes prompt-length dependence from decoding: full-prefix recomputation scales superlinearly from 512 to 8,192 tokens, while incremental decode time stays nearly flat and cuts total latency by up to $65.5\times$ on Qwen3-8B and $44.8\times$ on LFM2-2.6B.
However, incrementalization alone is insufficient inside a serving engine.
In Figure~\ref{fig:ablation-compute}(c--d), disabling engine kernel mapping leaves vLLM eager mode on source \texttt{DynamicCache}, which batches only aligned cohorts instead of ragged continuous batches; scaling to batch~16 therefore barely lowers latency.
Enabling kernel mapping binds state and compute to vLLM's paged and fused kernels; this cuts batch-16 latency by $7.52\times$ on Qwen3-8B and $9.17\times$ on LFM2-2.6B ($14.7\times$--$17.5\times$ faster decode) and speeds up batch-1 execution by $1.34\times$--$1.35\times$.

\mypar{Prefix recovery and COW.}
In multi-turn conversations, follow-up prompts rarely align with exact saved checkpoints.
Across interleaved three-turn ShareGPT sessions on native Qwen3-8B in Figure~\ref{fig:ablation-prefix}(a), exact matching hits 0 of 96 requests.
Derived recovery instead reuses cached state on 92 of 96 requests via backward truncation; this cuts prefill recomputation by $1.70\times$ ($1.95\times$ fewer recomputed tokens).
Controlled overlap confirms negligible overhead without sharing and up to $2.60\times$ prefill savings at 75\% overlap.
With paged COW in Figure~\ref{fig:ablation-prefix}(b), state copying drops by $40\times$--$1{,}225\times$.
Under the unified non-graphed decode executor, paged COW stays within 2.3\% of dense-copy decode (164.2 vs.\ 160.6~s on ShareGPT) and lowers end-to-end latency at 50\%--75\% sharing; on LFM2-2.6B, the compiler marks all 22 short-convolution states as length-bound and refuses backward truncation for 0 illegal recoveries across all workloads.

\mypar{State sharing and bounded retention.}
Figure~\ref{fig:ablation-state} shows when state-footprint reductions convert into serving throughput.
On Gemma3n-E2B in Figure~\ref{fig:ablation-state}(a--b), physical KV page sharing under a tight 256~MiB budget doubles peak concurrency and lifts throughput by $1.62\times$.
At 1~GiB, sharing still expands concurrency by $1.53\times$, but throughput converges to $1.01\times$ once execution shifts from memory-bound to compute-bound.
On LFM2-2.6B in Figure~\ref{fig:ablation-state}(c), derived $O(w)$ window retention bounds short-convolution state at a constant 0.34~MiB regardless of prefix length instead of 1.4~GiB and shrinks total retained cache by $6.4\times$--$6.5\times$.

\subsection{Cross-Platform Portability}
\label{sec:eval-portability}

\begin{figure*}[t]
  \centering
  \includegraphics[width=0.95\textwidth]{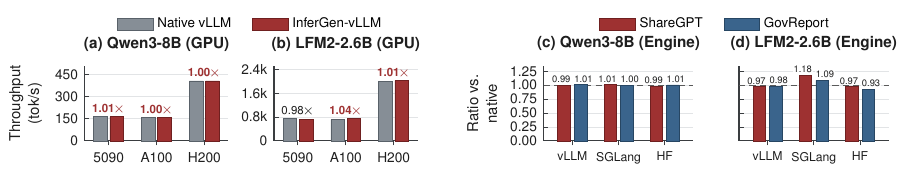}
  \caption{Portability across GPUs and engines: (a--b)~\sysname-vLLM vs.\ native vLLM on RTX~5090, A100~80~GB, and H200 (64 GovReport prompts, $\text{TP}=1$, 8~GiB budget); (c--d)~ratio vs.\ native vLLM, SGLang, and HF Transformers on RTX~5090 ($1.0\times$ = parity).}
  \label{fig:portability}
\end{figure*}

Because \sysname decouples architecture-agnostic graph derivation from thin backend adapters, the same compiled plan transfers across hardware generations and serving engines without retuning.
Across RTX~5090, A100~80~GB, and H200 (Figure~\ref{fig:portability}(a--b)), \sysname-vLLM maintains $0.98\times$--$1.04\times$ of native vLLM on both dense Qwen3-8B and hybrid LFM2-2.6B.
Across vLLM, SGLang~\cite{sglang}, and Transformers~\cite{transformers} on RTX~5090 (Figure~\ref{fig:portability}(c--d)), Qwen3-8B tracks every native engine within 1\%.
Hybrid LFM2-2.6B stays close to native vLLM and Transformers ($0.93\times$--$0.98\times$) and exceeds native SGLang by $1.09\times$--$1.18\times$, as the emitted plan fuses gate and up projections and binds directly to SGLang's causal-convolution kernels under full CUDA graphs and radix caching.

\subsection{Compilation Overhead}
\label{sec:eval-compile}

\begin{table}[t]
  \centering
  \caption{Cold compilation time (median of 3 runs, empty caches, batch~1, length 16; excludes model loading).
  \sysname-vLLM Total includes 0.00--0.12~s of frontend setup.
  $^\ddagger$Native falls back to Replay; vLLM emits incremental plans.}
  \label{tab:compile-cost}
  \footnotesize
  \setlength{\tabcolsep}{3.0pt}
  \begin{tabular}{@{}l r rrrr@{}}
    \toprule
    & \textbf{Native} & \multicolumn{4}{c}{\textbf{\sysname-vLLM (s)}} \\
    \cmidrule(lr){3-6}
    \textbf{Model} & \textbf{Total (s)} & \textbf{Cap.} & \textbf{Plan} & \textbf{Emit} & \textbf{Total} \\
    \midrule
    Qwen3-8B      &   6.7 &  2.6 &   2.5 &  2.4 &   7.5 \\
    Qwen3-30B-A3B &  40.8\rlap{$^\ddagger$} &  2.4 &   3.0 &  9.6 &  15.1 \\
    Qwen3.5-4B    &  12.7 &  0.9 &  10.8 &  2.7 &  14.4 \\
    Zamba2-2.7B   &   6.3 &  1.5 &   4.6 &  6.8 &  12.9 \\
    LFM2-2.6B     &   4.6 &  2.1 &   2.3 &  0.9 &   5.4 \\
    Gemma3n-E2B   &  13.7 &  3.7 &   5.9 &  1.0 &  10.6 \\
    Ouro-2.6B     &  21.4 &  2.7 &   3.6 & 19.9 &  26.2 \\
    NanoGPT~\#41  &   3.0 &  2.8 &   0.5 &  0.3 &   3.8 \\
    NanoGPT~\#85  &   4.8 &  3.1 &   1.1 &  0.2 &   4.5 \\
    \bottomrule
  \end{tabular}
\end{table}

Table~\ref{tab:compile-cost} breaks down cold compilation time across all nine architectures.
Capture finishes under 4~s for all models, while downstream cost reflects structure: recurrence analysis dominates Qwen3.5-4B (10.8~s), and emission dominates Ouro-2.6B (19.9~s) across 96 unrolled loop-attention sites.
Overall, \sysname-vLLM compiles all nine models in 3.8--26.2~s; \sysname-native derives eight of nine and falls back to Replay only on Qwen3-30B-A3B, where sparse MoE routing prevents static capture while vLLM maps the token-wise MoE block to fused MoE and derives KV state generically.
Because artifacts cache on disk, this one-time cost amortizes rapidly versus writing thousands of lines of engine-specific code (Figure~\ref{fig:model-integration}).

\section{Discussion and Limitations}
\label{sec:discussion}

\mypar{Graph capture limits.}
\sysname relies on \texttt{torch.export} to inspect ATen operator semantics.
Traceable PyTorch libraries expand automatically, while opaque custom CUDA or Triton kernels require a reference PyTorch decomposition or explicit dependency and transition rules.
Data-dependent control flow, including token-dependent early exit and variable-shape loop carries, also cannot be captured statically and triggers \texttt{Replay} fallback instead of emitting an invalid step.
In practice, developers derive incremental plans from a reference PyTorch \texttt{forward} first and bind hot regions to optimized kernels.

\mypar{Beyond prefix-stable decoding.}
Incremental reuse requires prefix stability, which is violated by operators that couple across the full sequence: bidirectional diffusion LLMs such as LLaDA~\cite{vllm-dllm-plugin}, bidirectional encoder blocks in prefix-LM or dynamic-resolution multimodal models, and layers using cross-sequence statistics such as per-tensor dynamic activation quantization.
\sysname conservatively rejects caching across these dependencies.
Bidirectional blocks remain limited to block-boundary recovery, and non-causal generation falls outside its scope.

\mypar{External kernel synthesis.}
Novel cross-token operators that do not match an engine adapter or generic Triton primitive (fused gated short convolution and ring-window attention) fall back to generic ATen paths.
This fallback preserves correctness and long-context speedups but trails fused kernels on short prompts.
For distributed execution, \sysname lowers a supplied TP, PP, or EP plan instead of searching parallelization strategies, and native FP8 tensors remain constrained by PyTorch meta-kernel support.
We leave integration of \sysname's region boundaries with kernel superoptimizers~\cite{mirage}, kernel-generation agents~\cite{kda,kevin,astra}, and automated parallel planners~\cite{alpa} to future work.

\section{Related Work}
\label{sec:related}

\mypar{Incremental computation.}
Classical incremental systems~\cite{cts,linview,dbsp,adapton} target arbitrary input mutations, while append-only autoregressive decoding permits simpler prefix-stability checks.
Streaming inference libraries~\cite{continual-inference,streaming-kws} convert pre-registered modules into stateful layers but cannot generalize across arbitrary ATen compositions.
Tempo~\cite{tempo} schedules dynamic deep learning across timesteps via a dedicated recurrent-tensor API, without cross-request heterogeneous prefix recovery or lowering into vLLM or SGLang.

\mypar{ML compilers.}
Tensor compilers~\cite{pytorch2,taso,tvm,ansor,roller,welder} optimize a single graph via fusion and code generation without synthesizing persistent state across calls; \sysname derives the step graph first and delegates per-step optimization to them.
Rematerialization systems~\cite{checkmate,dtr,capuchin} trade memory for recomputation under known lifetimes, while \sysname infers prefix stability to decide which tensors persist across steps.

\mypar{LLM inference engines.}
Specialized engines~\cite{deepinfer,tokenspeed,strata} target flagship families, while general-purpose engines~\cite{pagedattention,sglang,orca,sarathi,flashattention,flashinfer} rely on per-model decoders that drive pruning and out-of-tree maintenance~\cite{roadmap,deprecation-policy,remove-models,remove-ouro,model-plugins}.
Compatibility layers~\cite{transformers-backend} still require source models with compliant cache interfaces.
Hybrid state managers such as Jenga~\cite{jenga} and Marconi~\cite{marconi} coordinate heterogeneous memory and checkpointing; \sysname complements them by deriving retention, sharing, and $\mathcal{R}(S)$ directly from source code.

\section{Conclusion}
\label{sec:conclusion}

As LLM architectures evolve, model-specific inference
engineering makes ad hoc inference increasingly challenging.
We presented \sysname, a compiler and runtime for model-agnostic ad hoc LLM inference directly from unmodified PyTorch \texttt{forward} passes.
Across nine models, \sysname generates engine-ready
implementations in under 30~seconds, achieves up to
$789.1\times$ speedup over recomputation on unsupported
models, matches native vLLM throughput across six
supported models, and transfers cleanly to SGLang and
HuggingFace Transformers (up to $1.18\times$ native SGLang
throughput on hybrid LFM2-2.6B).

\bibliographystyle{plain}
\bibliography{infergen}

\begin{thebibliography}{10}

\bibitem{sarathi}
Amey Agrawal, Nitin Kedia, Ashish Panwar, Jayashree Mohan, Nipun Kwatra,
  Bhargav~S. Gulavani, Alexey Tumanov, and Ramachandran Ramjee.
\newblock {Taming Throughput-Latency Tradeoff in LLM Inference with
  Sarathi-Serve}.
\newblock In {\em Proceedings of the USENIX Symposium on Operating Systems
  Design and Implementation (OSDI)}, pages 117--134, 2024.

\bibitem{pytorch2}
Jason Ansel, Edward~Z. Yang, Horace He, Natalia Gimelshein, Animesh Jain,
  Michael Voznesensky, Bin Bao, Peter Bell, David Berard, Evgeni Burovski,
  Geeta Chauhan, Anjali Chourdia, Will Constable, Alban Desmaison, Zachary
  DeVito, Elias Ellison, Will Feng, Jiong Gong, Michael Gschwind, Brian Hirsh,
  Sherlock Huang, Kshiteej Kalambarkar, Laurent Kirsch, Michael Lazos, Mario
  Lezcano, Yanbo Liang, Jason Liang, Yinghai Lu, Chi-Keung Luk, Bert Maher,
  Yunjie Pan, Christian Puhrsch, Matthias Reso, Mark Saroufim, Marcos~Yukio
  Siraichi, Helen Suk, Shunting Zhang, Michael Suo, Phil Tillet, Xu~Zhao, Eikan
  Wang, Keren Zhou, Richard Zou, Xiaodong Wang, Ajit Mathews, William Wen,
  Gregory Chanan, Peng Wu, and Soumith Chintala.
\newblock {PyTorch 2: Faster Machine Learning Through Dynamic Python Bytecode
  Transformation and Graph Compilation}.
\newblock In {\em Proceedings of the ACM International Conference on
  Architectural Support for Programming Languages and Operating Systems
  (ASPLOS)}, pages 929--947, 2024.

\bibitem{kevin}
Carlo Baronio, Pietro Marsella, Ben Pan, Simon Guo, and Silas Alberti.
\newblock {Kevin: Multi-Turn RL for Generating CUDA Kernels}.
\newblock {\em arXiv preprint arXiv:2507.11948}, 2025.

\bibitem{dbsp}
Mihai Budiu, Tej Chajed, Frank McSherry, Leonid Ryzhyk, and Val Tannen.
\newblock {DBSP: Automatic Incremental View Maintenance for Rich Query
  Languages}.
\newblock {\em Proceedings of the VLDB Endowment (PVLDB)}, 16(7):1601--1614,
  2023.

\bibitem{skyrl}
Shiyi Cao, Dacheng Li, Fangzhou Zhao, Shuo Yuan, Sumanth~R. Hegde, Connor Chen,
  Charlie Ruan, Tyler Griggs, Shu Liu, Eric Tang, Richard Liaw, Philipp Moritz,
  Matei Zaharia, Joseph~E. Gonzalez, and Ion Stoica.
\newblock {SkyRL-Agent: Efficient RL Training for Multi-Turn LLM Agent}.
\newblock {\em arXiv preprint arXiv:2511.16108}, 2025.

\bibitem{humaneval}
Mark Chen, Jerry Tworek, Heewoo Jun, Qiming Yuan, Henrique~Ponde
  de~Oliveira~Pinto, Jared Kaplan, et~al.
\newblock {Evaluating Large Language Models Trained on Code}.
\newblock {\em arXiv preprint arXiv:2107.03374}, 2021.

\bibitem{tvm}
Tianqi Chen, Thierry Moreau, Ziheng Jiang, Lianmin Zheng, Eddie Yan, Haichen
  Shen, Meghan Cowan, Leyuan Wang, Yuwei Hu, Luis Ceze, Carlos Guestrin, and
  Arvind Krishnamurthy.
\newblock {TVM: An Automated End-to-End Optimizing Compiler for Deep Learning}.
\newblock In {\em Proceedings of the USENIX Symposium on Operating Systems
  Design and Implementation (OSDI)}, pages 578--594, 2018.

\bibitem{flashattention}
Tri Dao, Daniel~Y. Fu, Stefano Ermon, Atri Rudra, and Christopher R{\'e}.
\newblock {FlashAttention: Fast and Memory-Efficient Exact Attention with
  IO-Awareness}.
\newblock In {\em Advances in Neural Information Processing Systems (NeurIPS)},
  pages 16344--16359, 2022.

\bibitem{deepseek-v2}
{DeepSeek-AI}.
\newblock {DeepSeek-V2: A Strong, Economical, and Efficient Mixture-of-Experts
  Language Model}.
\newblock {\em arXiv preprint arXiv:2405.04434}, 2024.

\bibitem{deepinfer}
{DeepSeek-AI}.
\newblock {DeepInfer: High-Performance, Large-Scale Inference Framework for
  DeepSeek Models}.
\newblock \url{https://github.com/deepseek-ai/DeepInfer}, 2026.

\bibitem{lm-eval}
Leo Gao, Jonathan Tow, Baber Abbasi, Stella Biderman, Sid Black, Anthony
  DiPofi, Charles Foster, Laurence Golding, Jeffrey Hsu, Alain {Le Noac'h},
  Haonan Li, Kyle McDonell, Niklas Muennighoff, Chris Ociepa, Jason Phang,
  Laria Reynolds, Hailey Schoelkopf, Aviya Skowron, Lintang Sutawika, Eric
  Tang, Anish Thite, Ben Wang, Kevin Wang, and Andy Zou.
\newblock {A Framework for Few-Shot Language Model Evaluation}.
\newblock Zenodo, \url{https://doi.org/10.5281/zenodo.10256836}, 2023.

\bibitem{gemma3n}
{Gemma Team, Google DeepMind}.
\newblock {Gemma 3n: Mobile-First Multimodal Open Models}.
\newblock Hugging Face Model Card,
  \url{https://huggingface.co/google/gemma-3n-E2B-it}, 2025.

\bibitem{cts}
Paolo~G. Giarrusso, Yann R{\'e}gis-Gianas, and Philipp Schuster.
\newblock {Incremental $\lambda$-Calculus in Cache-Transfer Style: Static
  Memoization by Program Transformation}.
\newblock In {\em Proceedings of the European Symposium on Programming (ESOP)},
  pages 553--580, 2019.

\bibitem{zamba2}
Paolo Glorioso, Quentin Anthony, Yury Tokpanov, Anna Golubeva, Vasudev Shyam,
  James Whittington, Jonathan Pilault, and Beren Millidge.
\newblock {The Zamba2 Suite: Technical Report}.
\newblock {\em arXiv preprint arXiv:2411.15242}, 2024.

\bibitem{mamba}
Albert Gu and Tri Dao.
\newblock {Mamba: Linear-Time Sequence Modeling with Selective State Spaces}.
\newblock In {\em Conference on Language Modeling (COLM)}, 2024.

\bibitem{adapton}
Matthew~A. Hammer, Yit~Phang Khoo, Michael Hicks, and Jeffrey~S. Foster.
\newblock {Adapton: Composable, Demand-Driven Incremental Computation}.
\newblock In {\em Proceedings of the ACM SIGPLAN Conference on Programming
  Language Design and Implementation (PLDI)}, pages 156--166, 2014.

\bibitem{continual-inference}
Lukas Hedegaard and Alexandros Iosifidis.
\newblock {Continual Inference: A Library for Efficient Online Inference with
  Deep Neural Networks in PyTorch}.
\newblock In {\em Proceedings of the European Conference on Computer Vision
  (ECCV) Workshops}, pages 21--34, 2022.

\bibitem{govreport}
Luyang Huang, Shuyang Cao, Nikolaus Parulian, Heng Ji, and Lu~Wang.
\newblock {Efficient Attentions for Long Document Summarization}.
\newblock In {\em Proceedings of the Conference of the North American Chapter
  of the Association for Computational Linguistics: Human Language Technologies
  (NAACL)}, pages 1419--1436, 2021.

\bibitem{vllm-rlt}
{InferMatrixLab}.
\newblock {vllm-rlt: Serving Engine for Looped and Recurrent Transformers}.
\newblock \url{https://github.com/InferMatrixLab/vllm-rlt}, 2026.

\bibitem{checkmate}
Paras Jain, Ajay Jain, Aniruddha Nrusimha, Amir Gholami, Pieter Abbeel, Kurt
  Keutzer, Ion Stoica, and Joseph~E. Gonzalez.
\newblock {Checkmate: Breaking the Memory Wall with Optimal Tensor
  Rematerialization}.
\newblock In {\em Proceedings of Machine Learning and Systems (MLSys)}, pages
  497--511, 2020.

\bibitem{taso}
Zhihao Jia, Oded Padon, James Thomas, Todd Warszawski, Matei Zaharia, and Alex
  Aiken.
\newblock {TASO: Optimizing Deep Learning Computation with Automatic Generation
  of Graph Substitutions}.
\newblock In {\em Proceedings of the ACM Symposium on Operating Systems
  Principles (SOSP)}, pages 47--62, 2019.

\bibitem{modded-nanogpt}
Keller Jordan, Jeremy Bernstein, Brendan Rappazzo, {@fernbear.bsky.social},
  Boza Vlado, You Jiacheng, Franz Cesista, Braden Koszarsky, and
  {@Grad62304977}.
\newblock {modded-nanogpt: Speedrunning the NanoGPT Baseline}.
\newblock \url{https://github.com/KellerJordan/modded-nanogpt}, 2024.

\bibitem{autoresearch}
Andrej Karpathy.
\newblock {autoresearch}.
\newblock \url{https://github.com/karpathy/autoresearch}, 2026.

\bibitem{linear-attention}
Angelos Katharopoulos, Apoorv Vyas, Nikolaos Pappas, and Fran{\c{c}}ois
  Fleuret.
\newblock {Transformers are RNNs: Fast Autoregressive Transformers with Linear
  Attention}.
\newblock In {\em Proceedings of the International Conference on Machine
  Learning (ICML)}, pages 5156--5165, 2020.

\bibitem{dtr}
Marisa Kirisame, Steven Lyubomirsky, Altan Haan, Jennifer Brennan, Mike He,
  Jared Roesch, Tianqi Chen, and Zachary Tatlock.
\newblock {Dynamic Tensor Rematerialization}.
\newblock In {\em International Conference on Learning Representations (ICLR)},
  2021.

\bibitem{pagedattention}
Woosuk Kwon, Zhuohan Li, Siyuan Zhuang, Ying Sheng, Lianmin Zheng, Cody~Hao Yu,
  Joseph~E. Gonzalez, Hao Zhang, and Ion Stoica.
\newblock {Efficient Memory Management for Large Language Model Serving with
  PagedAttention}.
\newblock In {\em Proceedings of the ACM Symposium on Operating Systems
  Principles (SOSP)}, pages 611--626, 2023.

\bibitem{model-development}
Woosuk Kwon and {vLLM Contributors}.
\newblock {Changes in vLLM Model Development (RFC \#42770)}.
\newblock \url{https://github.com/vllm-project/vllm/issues/42770}, 2026.

\bibitem{torchtitan}
Wanchao Liang, Tianyu Liu, Less Wright, Will Constable, Andrew Gu, Chien-Chin
  Huang, Iris Zhang, Wei Feng, Howard Huang, Junjie Wang, Sanket~Jayant
  Purandare, Gokul Nadathur, and Stratos Idreos.
\newblock {TorchTitan: One-Stop PyTorch Native Solution for Production Ready
  LLM Pretraining}.
\newblock In {\em International Conference on Learning Representations (ICLR)},
  2025.

\bibitem{jamba}
Opher Lieber, Barak Lenz, Hofit Bata, Gal Cohen, Jhonathan Osin, Itay
  Dalmedigos, Erez Safahi, Shaked Meirom, Yonatan Belinkov, Shai
  Shalev-Shwartz, Omri Abend, Raz Alon, Tomer Asida, Amir Bergman, Roman
  Glozman, Michael Gokhman, Avashalom Manevich, Nir Ratner, Noam Rozen, Erez
  Shwartz, Mor Zusman, and Yoav Shoham.
\newblock {Jamba: A Hybrid Transformer-Mamba Language Model}.
\newblock In {\em International Conference on Learning Representations (ICLR)},
  2025.

\bibitem{tokenspeed}
{LightSeek Foundation}.
\newblock {TokenSpeed: High-Performance LLM Inference Engine}.
\newblock \url{https://github.com/lightseekorg/tokenspeed}, 2026.

\bibitem{lfm2}
{Liquid AI}.
\newblock {LFM2 Technical Report}.
\newblock {\em arXiv preprint arXiv:2511.23404}, 2025.

\bibitem{sympy}
Aaron Meurer, Christopher~P. Smith, Mateusz Paprocki, Ond{\v{r}}ej
  {\v{C}}ert{\'i}k, Sergey~B. Kirpichev, Matthew Rocklin, AMiT Kumar, Sergiu
  Ivanov, Jason~K. Moore, Sartaj Singh, Thilina Rathnayake, Sean Vig, Brian~E.
  Granger, Richard~P. Muller, Francesco Bonazzi, Harsh Gupta, Shivam Vats,
  Fredrik Johansson, Fabian Pedregosa, Matthew~J. Curry, Andy~R. Terrel,
  {\v{S}}t{\v{e}}p{\'a}n Rou{\v{c}}ka, Ashutosh Saboo, Isuru Fernando, Sumith
  Kulal, Robert Cimrman, and Anthony Scopatz.
\newblock {SymPy: Symbolic Computing in Python}.
\newblock {\em PeerJ Computer Science}, 3:e103, 2017.

\bibitem{linview}
Milos Nikolic, Mohammed ElSeidy, and Christoph Koch.
\newblock {LINVIEW: Incremental View Maintenance for Complex Analytical
  Queries}.
\newblock In {\em Proceedings of the ACM SIGMOD International Conference on
  Management of Data (SIGMOD)}, pages 253--264, 2014.

\bibitem{kda}
{NVIDIA Research}.
\newblock {Kernel Design Agents (KDA)}.
\newblock \url{https://github.com/NVlabs/kda}, 2026.

\bibitem{marconi}
Rui Pan, Zhuang Wang, Zhen Jia, Can Karakus, Luca Zancato, Tri Dao, Yida Wang,
  and Ravi Netravali.
\newblock {Marconi: Prefix Caching for the Era of Hybrid LLMs}.
\newblock In {\em Proceedings of Machine Learning and Systems (MLSys)}, 2025.

\bibitem{pytorch}
Adam Paszke, Sam Gross, Francisco Massa, Adam Lerer, James Bradbury, Gregory
  Chanan, Trevor Killeen, Zeming Lin, Natalia Gimelshein, Luca Antiga, Alban
  Desmaison, Andreas K{\"o}pf, Edward~Z. Yang, Zachary DeVito, Martin Raison,
  Alykhan Tejani, Sasank Chilamkurthy, Benoit Steiner, Lu~Fang, Junjie Bai, and
  Soumith Chintala.
\newblock {PyTorch: An Imperative Style, High-Performance Deep Learning
  Library}.
\newblock In {\em Advances in Neural Information Processing Systems (NeurIPS)},
  pages 8024--8035, 2019.

\bibitem{capuchin}
Xuan Peng, Xuanhua Shi, Hulin Dai, Hai Jin, Weiliang Ma, Qian Xiong, Fan Yang,
  and Xuehai Qian.
\newblock {Capuchin: Tensor-Based GPU Memory Management for Deep Learning}.
\newblock In {\em Proceedings of the ACM International Conference on
  Architectural Support for Programming Languages and Operating Systems
  (ASPLOS)}, pages 891--905, 2020.

\bibitem{qwen3}
{Qwen Team}.
\newblock {Qwen3 Technical Report}.
\newblock {\em arXiv preprint arXiv:2505.09388}, 2025.

\bibitem{qwen35}
{Qwen Team}.
\newblock {Qwen3.5: Towards Native Multimodal Agents}.
\newblock \url{https://qwen.ai/blog?id=qwen3.5}, 2026.

\bibitem{streaming-kws}
Oleg Rybakov, Natasha Kononenko, Niranjan Subrahmanya, Mirk{\'o} Visontai, and
  Stella Laurenzo.
\newblock {Streaming Keyword Spotting on Mobile Devices}.
\newblock In {\em Proceedings of Interspeech}, pages 2277--2281, 2020.

\bibitem{sharegpt}
{ShareGPT Contributors}.
\newblock {ShareGPT\_Vicuna\_unfiltered Dataset}.
\newblock Hugging Face Datasets,
  \url{https://huggingface.co/datasets/anon8231489123/ShareGPT_Vicuna_unfiltered},
  2023.

\bibitem{verl}
Guangming Sheng, Chi Zhang, Zilingfeng Ye, Xibin Wu, Wang Zhang, Ru~Zhang,
  Yanghua Peng, Haibin Lin, and Chuan Wu.
\newblock {HybridFlow: A Flexible and Efficient RLHF Framework}.
\newblock In {\em Proceedings of the European Conference on Computer Systems
  (EuroSys)}, pages 1279--1297, 2025.

\bibitem{welder}
Yining Shi, Zhi Yang, Jilong Xue, Lingxiao Ma, Yuqing Xia, Ziming Miao, Yuxiao
  Guo, Fan Yang, and Lidong Zhou.
\newblock {Welder: Scheduling Deep Learning Memory Access via Tile-Graph}.
\newblock In {\em Proceedings of the USENIX Symposium on Operating Systems
  Design and Implementation (OSDI)}, pages 701--718, 2023.

\bibitem{megatron}
Mohammad Shoeybi, Mostofa Patwary, Raul Puri, Patrick LeGresley, Jared Casper,
  and Bryan Catanzaro.
\newblock {Megatron-LM: Training Multi-Billion Parameter Language Models Using
  Model Parallelism}.
\newblock {\em arXiv preprint arXiv:1909.08053}, 2019.

\bibitem{tempo}
Pedro~F. Silvestre and Peter Pietzuch.
\newblock {Tempo: Compiled Dynamic Deep Learning with Symbolic Dependence
  Graphs}.
\newblock In {\em Proceedings of the ACM Symposium on Operating Systems
  Principles (SOSP)}, pages 572--588, 2025.

\bibitem{strata}
{Strata Contributors}.
\newblock {Strata: Local LLM Inference Engine}.
\newblock \url{https://github.com/niko1221/strata}, 2026.

\bibitem{model-plugins}
{vLLM Contributors}.
\newblock {Model Architecture Plugins (RFC \#7124)}.
\newblock \url{https://github.com/vllm-project/vllm/issues/7124}, 2024.

\bibitem{deprecation-policy}
{vLLM Contributors}.
\newblock {Model Deprecation Policy (RFC \#9669)}.
\newblock \url{https://github.com/vllm-project/vllm/issues/9669}, 2024.

\bibitem{vllm-diff-transformer}
{vLLM Contributors}.
\newblock {Support for Diff-Transformer to Limit Noise in Attention Calculation
  (Issue \#9480)}.
\newblock \url{https://github.com/vllm-project/vllm/issues/9480}, 2024.

\bibitem{vllm-dllm-plugin}
{vLLM Contributors}.
\newblock {dllm-plugin: Out-of-Tree vLLM Plugin for Block Diffusion Language
  Models}.
\newblock \url{https://github.com/vllm-project/dllm-plugin}, 2026.

\bibitem{remove-ouro}
{vLLM Contributors}.
\newblock {Remove Ouro Model Support (PR \#49786)}.
\newblock \url{https://github.com/vllm-project/vllm/pull/49786}, 2026.

\bibitem{remove-models}
{vLLM Contributors}.
\newblock {Remove Ten Deprecated Model Architectures (PR \#53608)}.
\newblock \url{https://github.com/vllm-project/vllm/pull/53608}, 2026.

\bibitem{transformers-backend}
{vLLM Contributors}.
\newblock {Supported Models: Transformers Modeling Backend, Custom Models, and
  Model Support Policy}.
\newblock \url{https://docs.vllm.ai/en/latest/models/supported_models/}, 2026.

\bibitem{roadmap}
{vLLM Contributors}.
\newblock {vLLM Q4 2026 Roadmap (Issue \#61024)}.
\newblock \url{https://github.com/vllm-project/vllm/issues/61024}, 2026.

\bibitem{astra}
Anjiang Wei, Tianran Sun, Yogesh Seenichamy, Hang Song, Anne Ouyang, Azalia
  Mirhoseini, Ke~Wang, and Alex Aiken.
\newblock {Astra: A Multi-Agent System for GPU Kernel Performance
  Optimization}.
\newblock {\em arXiv preprint arXiv:2509.07506}, 2025.

\bibitem{transformers}
Thomas Wolf, Lysandre Debut, Victor Sanh, Julien Chaumond, Clement Delangue,
  Anthony Moi, Pierric Cistac, Tim Rault, R{\'e}mi Louf, Morgan Funtowicz, Joe
  Davison, Sam Shleifer, Patrick von Platen, Clara Ma, Yacine Jernite, Julien
  Plu, Canwen Xu, Teven~Le Scao, Sylvain Gugger, Mariama Drame, Quentin Lhoest,
  and Alexander~M. Rush.
\newblock {Transformers: State-of-the-Art Natural Language Processing}.
\newblock In {\em Proceedings of the Conference on Empirical Methods in Natural
  Language Processing (EMNLP): System Demonstrations}, pages 38--45, 2020.

\bibitem{mirage}
Mengdi Wu, Xinhao Cheng, Shengyu Liu, Chunan Shi, Jianan Ji, Man~Kit Ao,
  Praveen Velliengiri, Xupeng Miao, Oded Padon, and Zhihao Jia.
\newblock {Mirage: A Multi-Level Superoptimizer for Tensor Programs}.
\newblock In {\em Proceedings of the USENIX Symposium on Operating Systems
  Design and Implementation (OSDI)}, pages 221--238, 2025.

\bibitem{flashinfer}
Zihao Ye, Lequn Chen, Ruihang Lai, Wuwei Lin, Yineng Zhang, Stephanie Wang,
  Tianqi Chen, Baris Kasikci, Vinod Grover, Arvind Krishnamurthy, and Luis
  Ceze.
\newblock {FlashInfer: Efficient and Customizable Attention Engine for LLM
  Inference Serving}.
\newblock In {\em Proceedings of Machine Learning and Systems (MLSys)}, 2025.

\bibitem{orca}
Gyeong-In Yu, Joo~Seong Jeong, Geon-Woo Kim, Soojeong Kim, and Byung-Gon Chun.
\newblock {Orca: A Distributed Serving System for Transformer-Based Generative
  Models}.
\newblock In {\em Proceedings of the USENIX Symposium on Operating Systems
  Design and Implementation (OSDI)}, pages 521--538, 2022.

\bibitem{jenga}
Chen Zhang, Kuntai Du, Shu Liu, Woosuk Kwon, Xiangxi Mo, Yufeng Wang, Xiaoxuan
  Liu, Kaichao You, Zhuohan Li, Mingsheng Long, Jidong Zhai, Joseph~E.
  Gonzalez, and Ion Stoica.
\newblock {Jenga: Effective Memory Management for Serving LLM with
  Heterogeneity}.
\newblock In {\em Proceedings of the ACM Symposium on Operating Systems
  Principles (SOSP)}, pages 446--461, 2025.

\bibitem{fsdp}
Yanli Zhao, Andrew Gu, Rohan Varma, Liang Luo, Chien-Chin Huang, Min Xu, Less
  Wright, Hamid Shojanazeri, Myle Ott, Sam Shleifer, Alban Desmaison, Can
  Balioglu, Pritam Damania, Bernard Nguyen, Geeta Chauhan, Yuchen Hao, Ajit
  Mathews, and Shen Li.
\newblock {PyTorch FSDP: Experiences on Scaling Fully Sharded Data Parallel}.
\newblock {\em Proceedings of the VLDB Endowment (PVLDB)}, 16(12):3848--3860,
  2023.

\bibitem{ansor}
Lianmin Zheng, Chengfan Jia, Minmin Sun, Zhao Wu, Cody~Hao Yu, Ameer Haj-Ali,
  Yida Wang, Jun Yang, Danyang Zhuo, Koushik Sen, Joseph~E. Gonzalez, and Ion
  Stoica.
\newblock {Ansor: Generating High-Performance Tensor Programs for Deep
  Learning}.
\newblock In {\em Proceedings of the USENIX Symposium on Operating Systems
  Design and Implementation (OSDI)}, pages 863--879, 2020.

\bibitem{alpa}
Lianmin Zheng, Zhuohan Li, Hao Zhang, Yonghao Zhuang, Zhifeng Chen, Yanping
  Huang, Yida Wang, Yuanzhong Xu, Danyang Zhuo, Eric~P. Xing, Joseph~E.
  Gonzalez, and Ion Stoica.
\newblock {Alpa: Automating Inter- and Intra-Operator Parallelism for
  Distributed Deep Learning}.
\newblock In {\em Proceedings of the USENIX Symposium on Operating Systems
  Design and Implementation (OSDI)}, pages 559--578, 2022.

\bibitem{sglang}
Lianmin Zheng, Liangsheng Yin, Zhiqiang Xie, Chuyue Sun, Jeff Huang, Cody~Hao
  Yu, Shiyi Cao, Christos Kozyrakis, Ion Stoica, Joseph~E. Gonzalez, Clark
  Barrett, and Ying Sheng.
\newblock {SGLang: Efficient Execution of Structured Language Model Programs}.
\newblock In {\em Advances in Neural Information Processing Systems (NeurIPS)},
  pages 62557--62583, 2024.

\bibitem{roller}
Hongyu Zhu, Ruofan Wu, Yijia Diao, Shanbin Ke, Haoyu Li, Chen Zhang, Jilong
  Xue, Lingxiao Ma, Yuqing Xia, Wei Cui, Fan Yang, Mao Yang, Lidong Zhou, Asaf
  Cidon, and Gennady Pekhimenko.
\newblock {ROLLER: Fast and Efficient Tensor Compilation for Deep Learning}.
\newblock In {\em Proceedings of the USENIX Symposium on Operating Systems
  Design and Implementation (OSDI)}, pages 233--248, 2022.

\bibitem{ouro}
Rui-Jie Zhu, Zixuan Wang, Kai Hua, Tianyu Zhang, Ziniu Li, Haoran Que, Boyi
  Wei, Zixin Wen, Fan Yin, He~Xing, Lu~Li, Jiajun Shi, Kaijing Ma, Shanda Li,
  Taylor Kergan, Andrew Smith, Xingwei Qu, Mude Hui, Bohong Wu, Qiyang Min,
  Hongzhi Huang, Xun Zhou, Wei Ye, Jiaheng Liu, Jian Yang, Yunfeng Shi,
  Chenghua Lin, Enduo Zhao, Tianle Cai, Ge~Zhang, Wenhao Huang, Yoshua Bengio,
  and Jason Eshraghian.
\newblock {Scaling Latent Reasoning via Looped Language Models}.
\newblock {\em arXiv preprint arXiv:2510.25741}, 2025.

\end{thebibliography}
\end{document}